# Statistical and generative calibration of AI ensemble precipitation forecasts at subseasonal leads over the United States

Mohammad G. Torghabeh[1*], Mohammad Khanjani[2]

[1]Grainger College of Engineering, University of Illinois at Urbana-Champaign, Urbana, Illinois, USA

[2]Independent Researcher

[*]Corresponding author: Mohammad.g.torghabeh@gmail.com

# Abstract

Subseasonal precipitation forecasts guide reservoir, drought and water allocation decisions. AI weather models produce large ensembles cheaply, but at weeks 3 to 6 their raw precipitation is biased and has too little spread. We compare eight statistical, neural and generative calibration methods, from quantile mapping and ensemble model output statistics (EMOS) to flow matching, for a 64 member HENS-SFNO ensemble over the contiguous United States. Methods are judged against a calibrated climatology and checked on a second truth product and four held out seasons. In summer, calibration removes the 12 % CRPS loss of raw forecasts and raises the spread ratio from 0.58 to 0.94. For basin totals, EMOS has significant skill over climatology in the held out winters. Flow matching predicts heavy weeks better than quantile mapping and produces more realistic summer fields. The framework, with a seam test for tiled generative models, applies to any AI ensemble.

# 1. Introduction

Precipitation forecasts for three to six weeks ahead fall between weather forecasts and seasonal outlooks, and many water decisions depend on them. Reservoir operators change releases several weeks before a wet or dry spell, and drought outlooks are updated on the same time scale. Planning for agriculture, flood preparation and water allocation also takes place at these leads (White et al., 2017). These forecasts are also among the most difficult to make. By weeks 3 to 6 most of the memory of the initial state has been lost. Slow drivers such as ENSO give seasonal forecasts their skill, but they explain only part of the variation from week to week (Mariotti et al., 2018). Of the common variables, precipitation is the least predictable at these leads. Over the United States, physics based systems have low skill, and this skill is found only in some regions, seasons and climate states (Vitart et al., 2017; Pegion et al., 2019; de Andrade et al., 2019; Mariotti et al., 2020).

Machine learning weather models have changed the way ensembles can be produced at these leads. FourCastNet (Pathak et al., 2022), Pangu-Weather (Bi et al., 2023), GraphCast (Lam et al., 2023), GenCast (Price et al., 2025) and AIFS (Lang et al., 2024) match or exceed the leading physics based systems at medium range, at a small fraction of the computational cost (Ben Bouallègue et al., 2024). Since one forecast takes only seconds on a single GPU, ensembles with hundreds or thousands of members can be run for every start date. HENS-SFNO, which is based on Spherical Fourier Neural Operators (Bonev et al., 2023), was designed for such huge ensembles and can be run well beyond two weeks (Mahesh et al., 2025a, 2025b). Coupled data driven models such as DLESyM remain stable over much longer periods and reproduce the large scale circulation on subseasonal and longer time scales (Weyn et al., 2021; Cresswell-Clay et al., 2025). With these systems it is possible, for the first time, to produce large subseasonal ensembles at a cost low enough for routine use in water applications.

For precipitation at weeks 3 to 6, however, the raw output of these models cannot be used directly. Most AI weather models are trained to minimise a mean error, which smooths small scale features and weakens extremes as the lead time increases (Ben Bouallègue et al., 2024; Olivetti and Messori, 2024). Ensembles that are generated by perturbing the initial state or the model weights often have too little spread. In many of these models precipitation is also diagnosed from other fields rather than learned together with the rest of the atmosphere. As a result, the ensemble may put the rain in the right regions but with the wrong amounts, too little spread and too few heavy weeks. Such an ensemble has to be calibrated before it can support decisions.

Statistical postprocessing provides well tested tools for this purpose (Vannitsem et al., 2021). Ensemble model output statistics fits a parametric distribution whose parameters depend on statistics of the ensemble (Gneiting et al., 2005). The censored, shifted gamma distribution accounts for the many zeros and the long right tail of precipitation (Scheuerer and Hamill, 2015a). Neural networks can predict the same parameters from many inputs at once (Rasp and Lerch, 2018; Schulz and Lerch, 2022), and quantile mapping is widely used to correct model precipitation before it is passed to hydrologic models. All of these methods calibrate each grid cell separately. The spatial structure is then restored by reordering the calibrated values according to the ranks of the raw members, as in ensemble copula coupling (Schefzik et al., 2013; Wilks, 2015). This reordering keeps the spatial pattern of the raw ensemble, whether that pattern is realistic or not. This matters for hydrologic applications, because a basin total or a distributed model depends on how the rain is divided between neighbouring cells.

Generative models take a different approach. Diffusion and flow matching models learn to sample whole fields from a conditional distribution (Karras et al., 2022; Lipman et al., 2023), so they can correct the amounts, the spread, the tails and the spatial structure in a single step. They already produce realistic precipitation fields in downscaling (Harris et al., 2022; Mardani et al., 2025) and in ensemble forecasting at medium range (Price et al., 2025). It is still an open question whether they can calibrate an AI ensemble at subseasonal leads, and the answer depends on how they are tested. Because skill at these leads is small, the result depends strongly on the reference forecast. A climatology that does not follow the local seasonal cycle makes almost any method appear skilful (Hamill and Juras, 2006). The results can also depend on which observation product is used as the truth, and flexible models trained on a few decades of data are prone to leakage between training and test years (Kapoor and Narayanan, 2023).

In this study we test how far calibration can improve an AI ensemble for weekly precipitation at weeks 3 to 6 over the contiguous United States. We take a 64 member HENS-SFNO ensemble and compare eight calibration methods, ranging from quantile mapping and a six parameter EMOS to neural networks and a flow matching generative model. The benchmark is a calibrated climatology built from the observed weeks near each target date. We address four questions. The first is whether a generative calibrator can beat calibrated climatology on the CRPS. The second is whether it forecasts heavy weeks better than climatology, quantile mapping and EMOS. The third is whether circulation predictors from a second AI model, DLESyM, and indices of the MJO and ENSO improve it. The fourth is whether it produces more realistic spatial structure than a per cell neural model combined with ensemble copula coupling. Every method is scored against Stage IV, the main methods also against IMERG, and the results are tested on four held out seasons that were not used during development.

The study makes four contributions. First, it provides a detailed diagnosis of the raw HENS-SFNO ensemble for weekly precipitation at weeks 3 to 6, covering its biases, its spread and its heavy weeks. Second, it shows what calibration can achieve against a strict benchmark. In particular, a simple EMOS has significant skill over climatology for river basin totals in the held out winters, and calibrating the basin totals directly works at least as well as calibrating each cell. Third, it shows that a flow matching calibrator forecasts heavy weeks better than quantile mapping and produces more realistic summer precipitation fields than per cell calibration with ensemble copula coupling. Fourth, it provides an evaluation framework that can be applied to any AI ensemble and any variable. The framework combines a calibrated climatology, fair and weighted scores, a year block bootstrap, two truth products, a holdout and a seam test for tiled generative models.

## 2. Data and forecast system

### 2.1. Forecast ensemble

The forecasts come from the HENS-SFNO ensemble (Mahesh et al., 2025a, 2025b), which we ran with NVIDIA Earth2Studio. HENS-SFNO combines several trained checkpoints of the Spherical Fourier Neural Operator (Bonev et al., 2023) with bred vector perturbations of the initial state. Precipitation is not a prognostic variable of the model. It is instead computed at each 6 hour step from the predicted atmospheric state by the PrecipitationAFNO diagnostic (Pathak et al., 2022). We ran 64 members from ERA5 initial conditions (Hersbach et al., 2020). At long leads, some members of an autoregressive model can drift into physically impossible states. We therefore checked every member against fixed physical bounds. A member was removed from the first time step at which it broke one of them, and all later steps of that member were treated as missing.

Forecasts were started once a week, twelve times in each season and year. Summer (JJA) forecasts were started between early June and late August, and winter (DJF) forecasts between early December and late February. The target is the weekly precipitation total at lead weeks 3, 4, 5 and 6, which are the sums over days 15 to 21, 22 to 28, 29 to 35 and 36 to 42 after initialisation. The development period contains 84 initialisations per season, in JJA 2017 to 2023 and DJF 2016/17 to 2022/23, which gives 336 forecast weeks per season. Another 48 initialisations, in JJA 2024, JJA 2025, DJF 2023/24 and DJF 2024/25, were set aside as a holdout. They were not opened until all modelling choices had been fixed. Table 1 summarises the setup. JJA and DJF refer to the season in which a forecast starts, so some target weeks fall in the following month.

**Table 1.** Forecast system, data and experimental design.

| Item | Setting |
|---|---|
| Forecast model | HENS-SFNO with the PrecipitationAFNO diagnostic (Earth2Studio 0.16), 64 members; a member is censored from its first physical-bound violation onward |
| Initialisations | Weekly, 12 per season-year (June to August and December to February); 84 per season in development and 48 in the holdout |
| Target | Weekly precipitation total at lead weeks 3, 4, 5 and 6 |
| Domain | Contiguous United States on a 0.25° grid (141 × 281); 13,722 land cells where Stage IV, IMERG and ERA5 are all defined |
| Primary truth | NCEP Stage IV 6-hourly analysis (GDEX archive), summed over the forecast week |
| Replicate truth | GPM IMERG V07 Final daily, seven daily totals per week; development folds only |
| Observed climatology | Weeks starting within ±15 days of the target date, 2002 to October 2023, excluding the test season-year and the target’s own season-year |
| Development | Leave one season-year out: JJA 2017 to 2023 and DJF 2016/17 to 2022/23 (7 + 7 folds) |
| Holdout | JJA 2024, JJA 2025, DJF 2023/24 and DJF 2024/25; final models refit on all development years and scored once |
| Scores | Fair CRPS; threshold-weighted CRPS above the slot q0.90; Brier score for exceeding the slot q0.90 and q0.95; variogram score of order 0.5 on 15 random cell pairs per cell within 500 km |
| Inference | Skill against B0 pooled over years, with 95% intervals from 10,000 year-block bootstrap draws |

## 2.2. Observations and verification domain

Stage IV precipitation analyses (Lin and Mitchell, 2005) serve as the primary truth. Stage IV combines radar estimates with gauge reports and is produced at the River Forecast Centers. Its quality therefore differs between regions and is lower in parts of the mountainous west (Nelson et al., 2016). We obtained the 6 hourly analyses from the GDEX archive and regridded them to the 0.25° forecast grid by area averaging. We then summed them over the same 28 steps that make up each forecast week. To check that the conclusions do not depend on a single product, we repeated the development experiment with GPM IMERG V07 Final (Huffman et al., 2023) as the truth. IMERG is distributed as daily totals from 00 to 24 UTC. An IMERG week is therefore the sum of seven daily totals and begins six hours later than the forecast week. We report this offset but do not correct for it.

The verification domain is the contiguous United States on a 0.25° grid of 141 by 281 cells. We kept the 13,722 land cells for which Stage IV was available in every development week and where IMERG and ERA5 were also defined (Fig. 1). For aggregation to river basins we used the 18 two digit hydrologic unit (HUC-2) regions of the Watershed Boundary Dataset (U.S. Geological Survey, 2013). New England has only five cells inside the domain, so it was excluded from the basin scores.

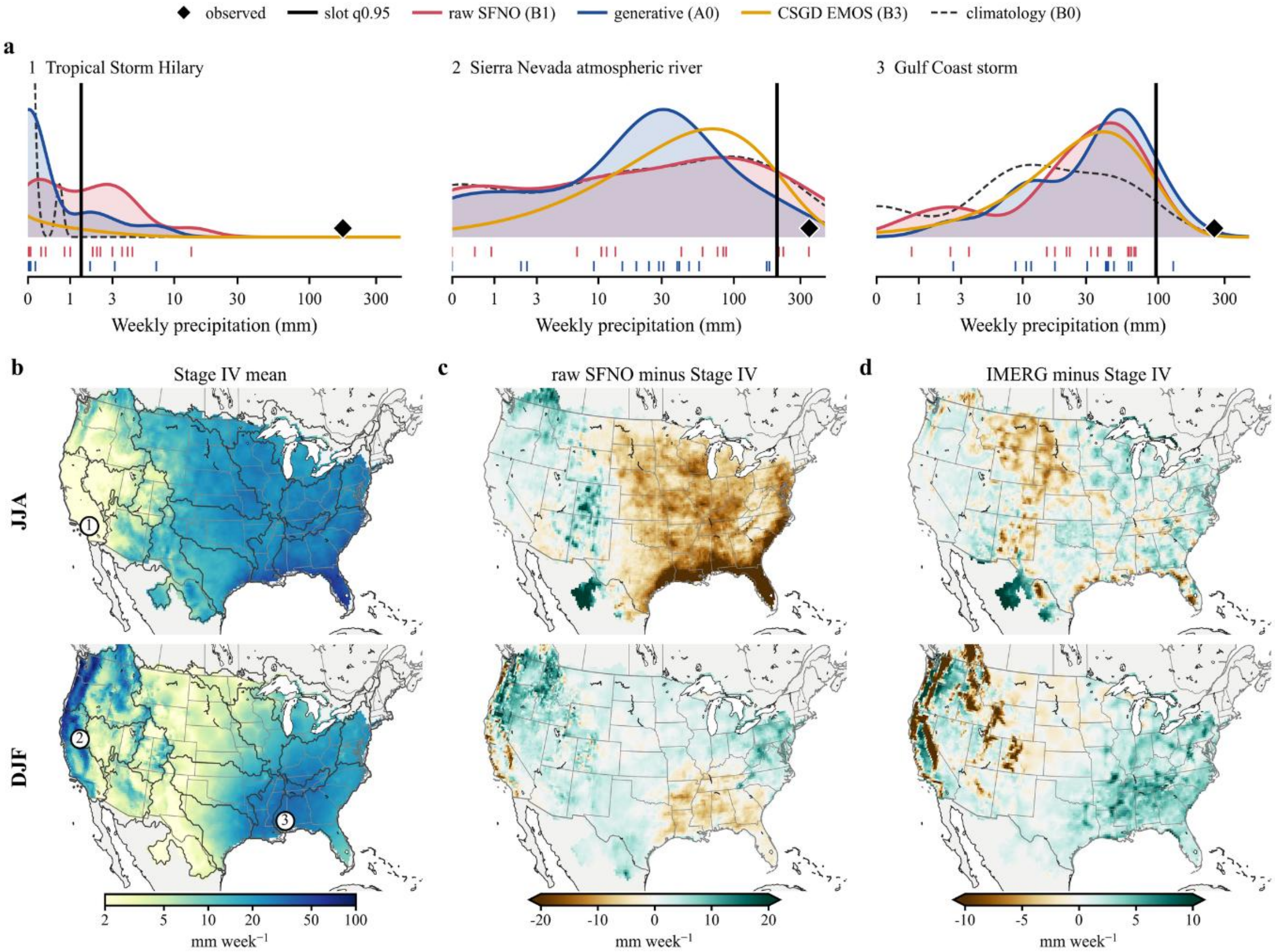

**Fig. 1.** Three extreme weeks and the seasonal climatology of the domain. (a) Distribution of the weekly total at one grid cell for three weeks, from the raw SFNO members, the generative calibrator A0, the CSGD EMOS B3 and the climatology B0. The weeks are Tropical Storm Hilary starting 19 August 2023 at lead week 6 (34.25° N, 117.5° W), an atmospheric river over the Sierra Nevada starting 29 December 2022 at lead week 5 (39.0° N, 120.5° W) and a Gulf Coast storm starting 27 December 2018 at lead week 4 (31.5° N, 88.75° W). Curves are kernel density estimates on a logarithmic axis, and ticks mark the individual members and samples. The black line is the 0.95 quantile of the climatological sample, and the diamond is the Stage IV total. (b) Mean weekly Stage IV total in JJA and DJF over 2002 to 2023, with the HUC-2 regions outlined and the three cells of (a) numbered. (c) Mean weekly total of the raw forecast minus that of Stage IV over the development weeks. (d) Mean weekly total of IMERG minus that of Stage IV over 2002 to 2023.

# 3. Methods

## 3.1. Experimental design

All models were evaluated by leaving one season year out. A season year runs from 1 May to 31 October for JJA and from 1 November to 30 April for DJF, so that a winter that crosses a calendar year is kept whole. Each season has seven folds. In each fold, one season year is the test set. For the neural networks, the latest of the remaining years is used for early stopping and, in the generative model, for choosing the guidance weight (Section 3.4), and the other years are used for fitting. B2 and B3 are fitted on all remaining years.

Leakage through the climatology needs special care in this setting. Several inputs and both the reference forecast and the target transform are built from observed climatology, and the climatological windows of nearby weeks overlap. A climatology that contains the target year therefore contains part of the target itself. Every climatology that a training example sees was computed without its own season year, and every climatology used at test time was computed without the test season year. Without this rule the training inputs carry information about the outcome that the test inputs do not have, and the calibrators learn to depend on it (Kapoor and Narayanan, 2023). We found this problem during development and repeated every run after correcting it.

## 3.2. Reference forecasts

Table 2 lists all methods. They range from a forecast that ignores the model completely to a flexible generative model.

**Table 2.** Reference forecasts and calibrators.

| Code | Method | Inputs | Output | Spatial dependence |
|---|---|---|---|---|
| B0 | Calibrated climatology | Observations only | Observed weeks from the climatology slot | Observed fields |
| B1 | Raw SFNO | – | 64 members | Forecast model |
| B2 | Quantile mapping | Member values, matched-period forecast and observed climatologies | 64 mapped members | Forecast model |
| B3 | CSGD EMOS (Scheuerer and Hamill, 2015) | Ensemble mean and spread, climatological moments | Censored shifted gamma per cell | ECC on raw members |

| Code | Method | Inputs | Output | Spatial dependence |
| --- | --- | --- | --- | --- |
| B5 | U-Net with CSGD head | 16 ensemble and static channels, calendar and lead | Censored shifted gamma per cell | ECC on raw members |
| B6 | Deterministic U-Net | As B5 | Single field | – |
| A0 | Generative flow matching U-Net | As B5 | Joint samples in climatological normal-score space, mapped through B0 quantiles | Learned |
| A1 | A0 with tropical indices | A0 inputs, ROMI and Niño 3.4 | As A0 | Learned |
| A2 | A0 with circulation predictors | A0 inputs, eight DLESyM z500 principal components | As A0 | Learned |
| A3 | A0 with both | A0 inputs, A1 and A2 predictors | As A0 | Learned |

The reference forecast for every skill score is a calibrated climatology (B0), which is an empirical distribution of observed weekly totals from the same time of year. For a target week starting on date $t$ in test season year $s$, the climatological sample is

$$\mathcal{S}(t) = \left\{ y(d) : |d - t|_{\mathrm{doy}} \leq 15 \text{ days},\ d \geq 1 \text{ Jan } 2002,\ \mathrm{sy}(d) \notin \{s, s_{\mathrm{own}}\},\ d \notin \text{holdout} \right\}, \quad (1)$$

where $y(d)$ is the observed total of the week starting on day $d$, $|\cdot|_{\mathrm{doy}}$ is the distance in days of the year, $\mathrm{sy}(d)$ is the season year of $d$ and $s_{\mathrm{own}}$ is the season year of the target. Each year contributes 31 overlapping weeks, so the sample holds several hundred values at every cell. B0 is calibrated by construction when the climate is stationary, keeps the observed spatial structure because its members are whole observed fields, and is hard to beat at subseasonal leads. A raw climatology that pools all days of a season would be a much weaker reference, and we did not use one.

The raw ensemble (B1) uses the 64 members as they are. In quantile mapping (B2), each member value $x$ is mapped through the forecast and observed climatologies of the training years,

$$\tilde{x} = \hat{F}_o^{-1}\left(\hat{F}_f(x)\right), \quad (2)$$

where $\hat{F}_f$ is the empirical distribution of member values from training initialisations within 15 days of the target date and $\hat{F}_o$ is the empirical distribution of observations on the same dates. Ties at zero are given mid ranks. B2 corrects the marginal distribution of each member but keeps the rank structure of the ensemble.

The CSGD EMOS (B3) follows Scheuerer and Hamill (2015a), and its predictive distribution at each cell is a censored, shifted gamma distribution. Let $G_{k,\theta}$ be the gamma distribution function with shape $k$ and scale $\theta$, written through its mean $\mu = k\theta$ and standard deviation $\sigma = \sqrt{k}\,\theta$. With a shift $\delta < 0$, the predictive distribution function is

$$F(y) = G_{k,\theta}(y - \delta), \qquad y \geq 0, \tag{3}$$

so that the probability of a dry week is $G_{k,\theta}(-\delta)$. The parameters are linked to the ensemble by

$$\mu = \frac{\mu_c}{\alpha_1} \log\left[1 + (e^{\alpha_1} - 1)\left(\alpha_2 + \alpha_3\,\mathrm{POP} + \alpha_4 \frac{\bar{x}}{\bar{x}_c}\right)\right], \qquad \sigma = \sigma_c\left(\alpha_5 \sqrt{\frac{\mu}{\mu_c}} + \alpha_6 \frac{\mathrm{MD}}{\bar{x}_c}\right), \qquad \delta = \delta_c, \tag{4}$$

where $\bar{x}$ is the ensemble mean, POP is the fraction of members with at least 1 mm, MD is the mean absolute difference between members, $\bar{x}_c$ is the mean of the ensemble mean over training initialisations near the target date, and $(\mu_c, \sigma_c, \delta_c)$ describe a CSGD fitted to the climatological sample $\mathcal{S}(t)$. The climatological parameters were obtained by matching the sample mean, coefficient of variation and dry fraction. The six coefficients $\alpha_1, \ldots, \alpha_6$ are positive, shared by all cells, and fitted separately for each lead week and fold by minimising the area weighted mean CRPS over training cells and weeks with the Nelder–Mead algorithm (Gneiting et al., 2005). With six coefficients and a very large number of training cases, B3 is the least flexible calibrator in the comparison.

We also trained two neural networks, a U-Net with a CSGD output (B5) and a deterministic U-Net (B6). B5 is a convolutional U-Net (Ronneberger et al., 2015) with FiLM conditioning (Perez et al., 2018) that maps a stack of 16 input fields to the three CSGD parameters at every cell, in the spirit of Rasp and Lerch (2018). The input fields are a domain mask, the fraction of wet members and its anomaly from the forecast climatology, four quantiles (0.10, 0.50, 0.90 and 0.99) of the members after a $\log(1 + x)$ transform, the percentile rank of each of these quantiles within the forecast climatology, the standardised ensemble mean of total column water vapour, elevation, land fraction, and the 0.50 and 0.90 quantiles of $\mathcal{S}(t)$. A global vector with the sine and cosine of the day of year and the lead week enters through FiLM layers. B5 was trained on the closed form CRPS of the CSGD. B6 uses the same network with one output, trained on the mean absolute error. It gives a single field and is included to show what a point forecast scores against probabilistic references. Its CRPS is the absolute error.

### 3.3. Spatial dependence for methods without it

B3 and B5 give a separate distribution at each cell and say nothing about how cells vary together. For the variogram and basin scores we gave them spatial structure by ensemble copula coupling (ECC; Schefzik et al., 2013). At each cell we drew $M$ equally spaced quantiles $q_{(1)} \leq \cdots \leq q_{(M)}$ from the predictive distribution, where $M$ is the number of members that survived the bound check, and assigned them to members by rank,

$$\hat{y}_m = q_{(\mathrm{rank}(x_m))}, \qquad m = 1, \ldots, M, \tag{5}$$

with $x_m$ the raw value of member $m$ at that cell. The calibrated members then share the rank pattern, and so the spatial dependence, of the raw ensemble.

### 3.4. Generative calibrator

The generative calibrator (A0) draws whole precipitation fields from a distribution conditioned on the forecast. Instead of modelling precipitation in millimetres, which has a point mass at zero and a long upper tail, it works in a normal score space defined by the observed climatology (Bogner et al., 2012). An observed total $y$ at a cell is first converted to a randomised probability integral transform within the climatological sample $\mathcal{S}(t)$ of $n$ values,

$$u = \frac{\#\{s \in \mathcal{S}(t) : s < y\} + U\left(\#\{s \in \mathcal{S}(t) : s = y\} + 1\right)}{n+1}, \qquad U \sim \mathcal{U}(0,1), \tag{6}$$

and then to a normal score $z = \Phi^{-1}(u)$, where $\Phi$ is the standard normal distribution function. The random term spreads tied dry values evenly, so $z$ is continuous and, when the forecast carries no information, standard normal. A sample $z^*$ drawn by the model is mapped back to millimetres through the empirical quantile function of the same climatology,

$$\hat{y} = \hat{F}^{-1}_{\mathcal{S}(t)}\left(\Phi(z^*)\right). \tag{7}$$

In this space, the climatological forecast B0 has a standard normal distribution at every cell, while its fields keep the spatial dependence of the observed weeks, and calibration means learning how the forecast shifts and reshapes that distribution.

The model is trained by flow matching (Lipman et al., 2023). Let $\mathbf{z}_0$ be a field of standard normal noise, $\mathbf{z}_1$ the normal score field of the observed week, $\mathbf{c}$ the conditioning inputs and $\tau \in [0,1]$ a time variable. A network $\mathbf{v}_\phi$ learns the velocity that carries noise to data along straight paths by minimising

$$\mathcal{L}(\phi) = \mathbb{E}_{\tau,\mathbf{z}_0,\mathbf{z}_1} \left\| \mathbf{v}_\phi(\mathbf{z}_\tau, \tau, \mathbf{c}) - (\mathbf{z}_1 - \mathbf{z}_0) \right\|^2, \qquad \mathbf{z}_\tau = (1 - \tau)\, \mathbf{z}_0 + \tau\, \mathbf{z}_1, \tag{8}$$

with the loss taken over valid cells only. The network is a FiLM U-Net with the same 16 input fields as B5, the current state $\mathbf{z}_\tau$ as an extra channel, and the time $\tau$ added to the global vector. During training the forecast inputs were replaced by zeros in 20 % of the examples, leaving only the mask. The same network therefore also learns the unconditional velocity $\mathbf{v}_\phi(\mathbf{z}_\tau, \tau, \varnothing)$, which in normal score space carries noise to climatology. At sampling time the two velocities are combined as in classifier free guidance (Ho and Salimans, 2021),

$$\mathbf{v}_w = \mathbf{v}_\phi(\mathbf{z}_\tau, \tau, \varnothing) + w \left[ \mathbf{v}_\phi(\mathbf{z}_\tau, \tau, \mathbf{c}) - \mathbf{v}_\phi(\mathbf{z}_\tau, \tau, \varnothing) \right], \qquad w \in [0,1]. \tag{9}$$

The weight $w$ moves the forecast between a learned climatology ($w = 0$) and the fully conditional model ($w = 1$). It was chosen in each fold from $\{0,0.25,0.5,0.75,1\}$ by the CRPS of the validation year. Samples are produced by integrating $d\mathbf{z}/d\tau = \mathbf{v}_w$ from $\tau = 0$ to 1 with 32 steps of Heun’s method (Karras et al., 2022),

$$\mathbf{z}' = \mathbf{z}_i + \Delta\tau\, \mathbf{v}_w(\mathbf{z}_i, \tau_i), \qquad \mathbf{z}_{i+1} = \mathbf{z}_i + \frac{\Delta\tau}{2} \left[ \mathbf{v}_w(\mathbf{z}_i, \tau_i) + \mathbf{v}_w(\mathbf{z}', \tau_{i+1}) \right], \tag{10}$$

with a plain Euler step at the last step. We drew 64 samples for each forecast week.

The network works on patches of 32 by 32 cells, and the domain is covered by overlapping patches with a stride of 24 cells. At every integration step the velocity is computed on all patches of the current full field and the patch outputs are blended into one field,

$$\mathbf{v}(\mathbf{r}) = \frac{\sum_p h_p(\mathbf{r})\, \mathbf{v}_p(\mathbf{r})}{\sum_p h_p(\mathbf{r})}, \tag{11}$$

where $h_p$ is a separable Hann window centred on patch $p$ with a small positive floor. Because the state is a single field and the starting noise is drawn once for the whole domain, overlapping patches always see the same values and the blending does not create seams. We checked this with a test on synthetic random fields described in Section 3.6.

Training used the AdamW optimiser (Loshchilov and Hutter, 2019) with a one cycle learning rate schedule (Smith and Topin, 2019), a peak learning rate of $2 \times 10^{-4}$, weight decay of $10^{-2}$, dropout of 0.1 and batches of 64 patches. Examples from both seasons were pooled, with the season carried by the calendar inputs. The network was trained for up to 20,000 steps and the step with the lowest validation CRPS was kept. B5 and B6 were trained in the same way, and B5 used a network of half the width. For the holdout, each model was refitted on all development years with the number of steps and the guidance weight fixed at the median of the development folds.

Three further arms test whether information about the large scale state helps. A1 adds to the global vector the two components and the amplitude of ROMI, an index of the Madden–Julian Oscillation based on outgoing longwave radiation (Kiladis et al., 2014), and the Niño 3.4 index (Trenberth, 1997), all at initialisation. A2 adds the first eight principal components of 500 hPa height anomalies over the North Pacific and North America (20° to 70° N, 150° E to 60° W) forecast by the DLESyM model (Cresswell-Clay et al., 2025), with the components fitted on training initialisations only. A3 adds both. Everything else is as in A0.

### 3.5. Scores

All scores were computed on the 13,722 domain cells and weighted by the cosine of latitude, and a cell entered the comparison for a given week only if every method had a valid forecast there.

For an ensemble or sample $x_1, \ldots, x_n$ and an outcome $y$, we used the fair continuous ranked probability score (CRPS) of Ferro (2014),

$$\mathrm{CRPS_f}(x, y) = \frac{1}{n} \sum_{i=1}^{n} |x_i - y| - \frac{1}{2n(n-1)} \sum_{i=1}^{n} \sum_{j=1}^{n} |x_i - x_j|, \tag{12}$$

which does not penalise a sample for its finite size and so allows the 64 member ensembles to be compared with B0, whose sample is larger. For the CSGD methods the CRPS was computed in closed form (Scheuerer and Hamill, 2015a). For basin totals, B3 and B5 are represented by their ECC members, which are evenly spaced quantiles rather than random draws, so we scored them with the standard ensemble CRPS, to which the finite size correction does not apply.

To focus on heavy weeks we used the threshold weighted CRPS (Gneiting and Ranjan, 2011) with the chaining function $v(x) = \max(x, t_{90})$, where $t_{90}$ is the 0.90 quantile of $\mathcal{S}(t)$ at the cell (Allen, 2024),

$$\mathrm{twCRPS}(F, y) = \mathrm{CRPS}\left(F \circ v^{-1}, v(y)\right). \tag{13}$$

In practice the sample members and the outcome are each replaced by their maximum with $t_{90}$ before the CRPS is computed. The score is zero when both the forecast and the outcome stay below the threshold.

For the events that the weekly total exceeds the climatological 0.90 or 0.95 quantile, with forecast probability $p$ and outcome $o \in \{0,1\}$, the Brier score is $(p - o)^2$ (Brier, 1950).

Spatial structure was scored with the variogram score of order 0.5 (Scheuerer and Hamill, 2015b),

$$\mathrm{VS}_{0.5} = \sum_{(i,j) \in \mathcal{P}} \left( |y_i - y_j|^{0.5} - \frac{1}{n} \sum_{m=1}^{n} |x_{m,i} - x_{m,j}|^{0.5} \right)^2, \tag{14}$$

where $\mathcal{P}$ is a fixed random set of about 15 partner cells per cell within 500 km. The score rewards forecasts whose members vary together across neighbouring cells in the way the observations do. For B0 we used 128 randomly chosen climatological fields.

For a method $A$ and a reference $R$, skill was computed from scores summed over all cells and weeks of a season,

$$\mathrm{SS}_{A,R} = 1 - \frac{\sum_y S_A^{(y)}}{\sum_y S_R^{(y)}}, \tag{15}$$

where $S^{(y)}$ is the weighted score total of test season year $y$. Weeks in the same season year share weather regimes and overlap in their forecast windows, so they are not independent. We therefore resampled whole season years with replacement, 10,000 times, and took the 2.5 and 97.5 percentiles of the resampled skill as a 95 % interval (Künsch, 1989). A hypothesis was counted as supported when the interval excluded zero in the stated direction. For a contrast between two methods, we report the difference of their skills against B0.

We also report reliability diagrams for the 0.90 and 0.95 exceedance events in ten probability bins (Bröcker and Smith, 2007), the ratio of ensemble spread to the error of the ensemble mean (Fortin et al., 2014),

$$\mathrm{SSR} = \sqrt{\frac{M+1}{M}\frac{\overline{s^2}}{\overline{(\bar{x}-y)^2}}}, \tag{16}$$

where $\overline{s^2}$ is the average ensemble variance and the factor $(M+1)/M$ corrects for a finite ensemble of $M$ members, the ratio of the forecast to the observed 0.99 quantile pooled over members, cells and weeks, the CRPS of HUC-2 basin mean weekly totals, where each member is averaged over the valid cells of a basin with cosine of latitude weights and must cover at least 95 % of them, and Diebold–Mariano tests (Diebold and Mariano, 1995) on the series of CRPS differences between each method and B0 by initialisation, using a Newey–West variance with five lags. These diagnostics are descriptive and do not decide any hypothesis.

### 3.6. Hypotheses and checks

We tested four hypotheses. H1 states that at least one generative arm has higher CRPS skill than B0. The best arm is the generative arm with the highest development CRPS skill in a season, which was A0 in both seasons. H2 states that the best arm beats B0, B2 and B3 on the threshold weighted CRPS. H3 states that the circulation predictors help, so that A2 beats A0. H4 states that the best arm has better spatial structure than B5 with ECC, measured by the variogram score. The power analysis showed that winter, with seven season years and larger variability between years, could not detect the effects that the summer analysis could. Winter results are therefore reported as descriptive, and the decisions rest on summer.

H4 depends on the tiling of Section 3.4, which could in principle add or remove structure at patch edges. Before H4 could be claimed, the tiling had to pass a seam test. We generated 128 stationary Gaussian random fields with a correlation length of 11 cells, passed them through the patch extraction and blending with an identity map, and compared the semivariogram of cell pairs whose midpoint lies within half a cell of a patch edge with that of pairs whose midpoint lies at least three cells from every edge. The test passed if the ratio stayed within 5 % at every lag up to 500 km along both grid directions. As a negative control we blended an independent random field for each patch, which must fail the same test.

Two confirmations follow the development analysis. The holdout scores the final models once on the four later seasons and counts a contrast as confirmed when the holdout value has the same sign as the cross validation estimate and lies inside its 95 % interval. The IMERG replicate repeats the development analysis for B0, B1, B2, B3, B5 and A0 with IMERG as the truth, including the climatology, the targets and all fitted parameters. In addition to these contrasts, we also scored the HUC-2 basin totals on the holdout. With two years per season, the interval for this check comes from 10,000 bootstrap samples of the 24 holdout initialisations in each season. Because neighbouring start dates can share weather, we repeated the bootstrap with runs of four consecutive initialisations within each year, and we also report each year and each lead week separately. To test whether the basin gain needs calibrated fields, we also fitted the B3 model directly to the basin means of the raw ensemble and of the observations, and scored it on the same basin means as the other methods.

# 4. Results

## 4.1. The raw forecasts

The raw ensemble represents where it rains much better than how much it rains. Across all cells, the logarithm of the seasonal mean weekly total of the forecast is correlated with that of Stage IV at 0.84 in summer and 0.92 in winter. The amounts, however, are biased in opposite directions in the two seasons (Fig. 1c, d). In summer the forecast is too dry. Its mean weekly total is 22 % below the observed mean, and 66 % of the cells have a deficit. The deficit lies east of the Rockies and is largest over the Southeast, where the forecast misses about 15 mm per week, while the West is slightly too wet. In winter the forecast is too wet, with a mean 15 % above the observed mean and the largest excess over the Northeast and along the West Coast. Almost everywhere, the difference between IMERG and Stage IV is smaller than the forecast bias (Fig. 1d). The difference is largest in winter, when IMERG is drier than Stage IV along the West Coast and wetter over the Southeast and the Northeast.

In summer the ensemble also has far too little spread and too few heavy weeks. Pooled over the domain, the ratio of the ensemble spread to the error of the ensemble mean is 0.58. It increases only slowly with lead, from 0.57 at week 3 to 0.61 at week 6 (Fig. 2c). The forecast 0.99 quantile, pooled over members, cells and weeks, is 0.68 of the observed value. At single cells, 75 % of the cells have a forecast 0.99 quantile below the observed one (Fig. 2a, d). The deficit is strongest over the Southeast, where the median ratio is 0.57, and over the central United States. Along the West Coast, by contrast, the summer tails are too heavy. The winter ensemble behaves differently. Its spread ratio is close to 0.9 at all leads and its pooled 0.99 quantile ratio is 0.93. The cell ratios are centred slightly above one, with tails that are too heavy over the West and the Northeast and too light over the Southeast.

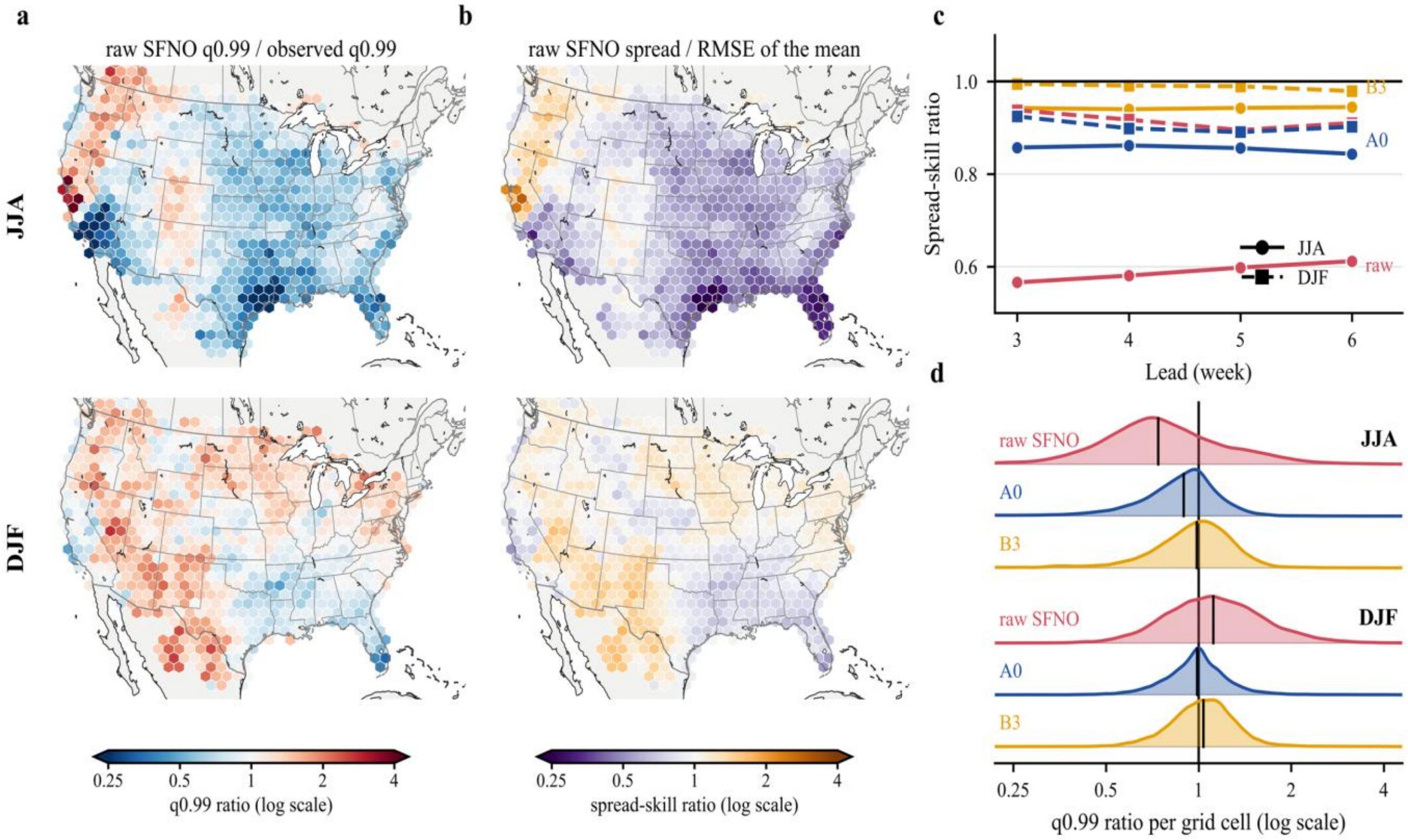

**Fig. 2.** Diagnosis of the raw forecasts at lead weeks 3 to 6. (a) Ratio of the forecast 0.99 quantile of weekly totals to the observed one, averaged within hexagons on a logarithmic scale. (b) Ratio of the ensemble spread to the RMSE of the ensemble mean, corrected for the finite ensemble size. (c) Spread ratio by lead week for the raw ensemble, A0 and B3, pooled over the domain, for JJA (solid lines) and DJF (dashed lines). (d) Distribution over grid cells of the 0.99 quantile ratio for the raw ensemble, A0 and B3, with vertical lines at the medians.

Calibration corrects most of these errors. B3 raises the summer spread ratio to 0.94 and the pooled 0.99 quantile ratio to 1.03, and its spread ratio stays constant with lead (Fig. 2c). The generative model A0 raises the summer spread ratio to 0.85 and the 0.99 quantile ratio to 0.91, but it still has too little spread and too few of the heaviest weeks. Part of this shortfall comes from its design. A0 maps its samples back through the empirical quantiles of the climatological sample, so it cannot produce a weekly total larger than the largest value in that sample.

## 4.2. Skill against climatology

No calibrated forecast beats climatology in both seasons by a margin that is clear of sampling uncertainty (Fig. 3, Table S1). The raw ensemble is much worse than B0, with a CRPS skill of −0.117 [−0.130, −0.100] in summer and −0.031 [−0.079, 0.006] in winter. The deterministic U-Net B6 has a CRPS skill near −0.37 in both seasons, because a single field cannot represent the spread of the weekly total three to six weeks ahead. Quantile mapping removes the bias but not the excess sharpness, so B2 remains below B0 in both seasons (−0.014 [−0.019, −0.008] in summer).

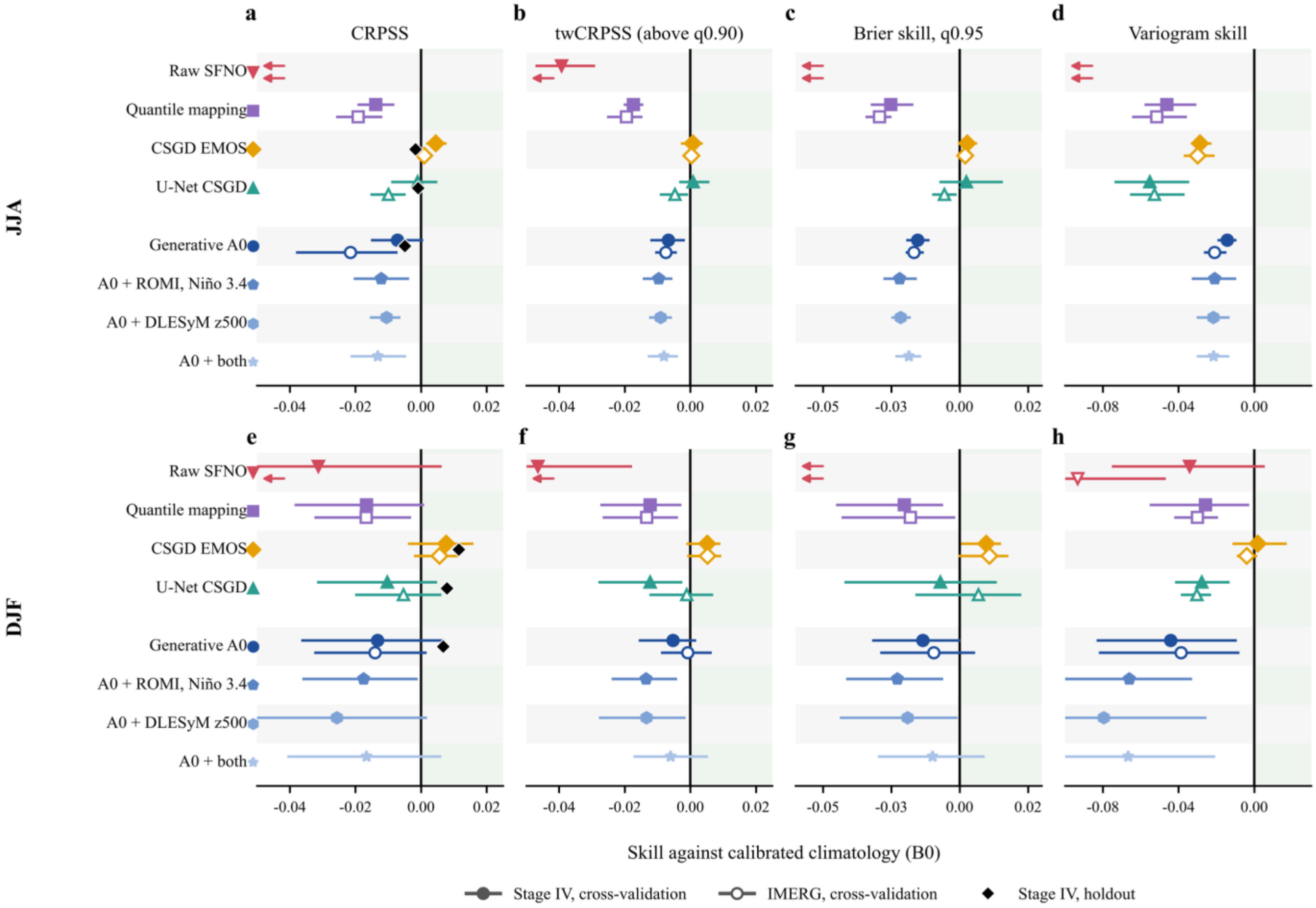

**Fig. 3.** Skill against calibrated climatology (B0) in JJA (a to d) and DJF (e to h). The scores are the CRPS, the threshold weighted CRPS above the climatological 0.90 quantile, the Brier score for exceeding the 0.95 quantile and the variogram score. Filled symbols use Stage IV as the truth and open symbols use IMERG, and horizontal lines are 95 % intervals from a block bootstrap over season years. Black diamonds are the holdout values on Stage IV. Arrows mark values of the raw ensemble that fall below the axis range (Table S1). The deterministic U-Net B6 is not shown, and its CRPS skill is −0.37 in JJA and −0.39 in DJF.

Only the EMOS, which has few parameters, reaches positive skill. B3 has a CRPS skill of +0.0045 [0.0015, 0.0078] in summer and +0.0077 [−0.0040, 0.0160] in winter. Its Brier skill for exceeding the climatological 0.90 quantile is +0.006 [0.003, 0.010] in summer and +0.012 [0.002, 0.019] in winter. B5 uses the same CSGD distribution but predicts its parameters with a U-Net, and it is close to B0 (−0.001 [−0.009, 0.005] in summer and −0.010 [−0.032, 0.005] in winter).

The generative arms are below B0 in both seasons (Table 3). In summer A0 has a CRPS skill of −0.007 [−0.016, 0.001]. The three arms with extra predictors are lower still, between −0.010 and −0.013, with intervals that exclude zero. H1 is therefore not supported. The DLESyM circulation components did not help either. The difference between A2 and A0 is −0.003 [−0.009, 0.004] in summer, so H3 is not supported, and in winter A2 is the weakest arm (−0.026 [−0.056, 0.002]). The Brier scores show the same order. With only 84 initialisations per season for training, adding predictors made the model slightly worse rather than better.

**Table 3.** Hypotheses. Values are cross validation estimates with 95 % year block bootstrap intervals, and the holdout is scored once on Stage IV. Contrasts between two methods are differences of their skills against B0.

| Hypothesis | Season | Contrast | Stage IV, cross-validation | Stage IV, holdout | IMERG, cross-validation |
| --- | --- | --- | --- | --- | --- |
| H1. Best arm (A0) beats B0 | JJA | CRPSS | −0.007 [−0.016, 0.001] | −0.005 | −0.022 [−0.038, −0.007] |
| | DJF | CRPSS | −0.013 [−0.036, 0.007] | +0.007 | −0.014 [−0.033, 0.002] |
| H2. A0 beats B0, B2 and B3 on tails | JJA | twCRPSS vs B0 | −0.007 [−0.012, −0.002] | – | −0.008 [−0.011, −0.004] |
| | DJF | twCRPSS vs B0 | −0.005 [−0.016, 0.002] | – | −0.001 [−0.009, 0.007] |
| | JJA | Δ twCRPSS (A0 − B2) | +0.011 [0.004, 0.016] | +0.013 | +0.012 [0.007, 0.019] |
| | DJF | Δ twCRPSS (A0 − B2) | +0.007 [−0.005, 0.022] | +0.011 | +0.012 [0.001, 0.024] |
| | JJA | Δ twCRPSS (A0 − B3) | −0.007 [−0.015, 0.001] | – | −0.008 [−0.013, −0.002] |
| | DJF | Δ twCRPSS (A0 − B3) | −0.011 [−0.020, −0.003] | – | −0.006 [−0.013, 0.001] |
| H3. Circulation predictors help (A2 vs A0) | JJA | CRPSS difference | −0.003 [−0.009, 0.004] | – | – |
| | DJF | CRPSS difference | −0.012 [−0.031, 0.002] | – | – |
| H4. A0 has better spatial structure than B5 | JJA | Δ variogram skill (A0 − B5) | +0.041 [0.018, 0.060] | +0.004 | +0.032 [0.014, 0.044] |
| | DJF | Δ variogram skill (A0 − B5) | −0.017 [−0.053, 0.018] | −0.027 | −0.008 [−0.050, 0.019] |

In summary, H1 is not supported. H2 is not supported either, because A0 beats B2 but not B0 or B3. H3 is not supported in JJA, and in DJF it is descriptive only. H4 is supported in JJA on Stage

IV and on IMERG, after the seam test was passed. In the holdout it kept its sign but was smaller than its cross validation interval. It is not supported in DJF.

## 4.3. Where skill appears

The skill maps (Fig. 4) show regional structure that the domain averages hide, but no region has large skill. In summer, B3 has small positive CRPS skill over the eastern half of the domain, about 0.01 over the Northeast and the Midwest, and this skill is significant at only a few hexagons. A0 is close to or below B0 over most of the domain. Its largest losses are over the Great Plains and the Southeast, and it is positive only along the West Coast. In winter, B3 is positive over the Midwest, the Ohio Valley and the interior West and near zero along the West Coast. In the same season A0 and B5 are below B0 in most regions, with the largest losses along the West Coast and in the Northeast.

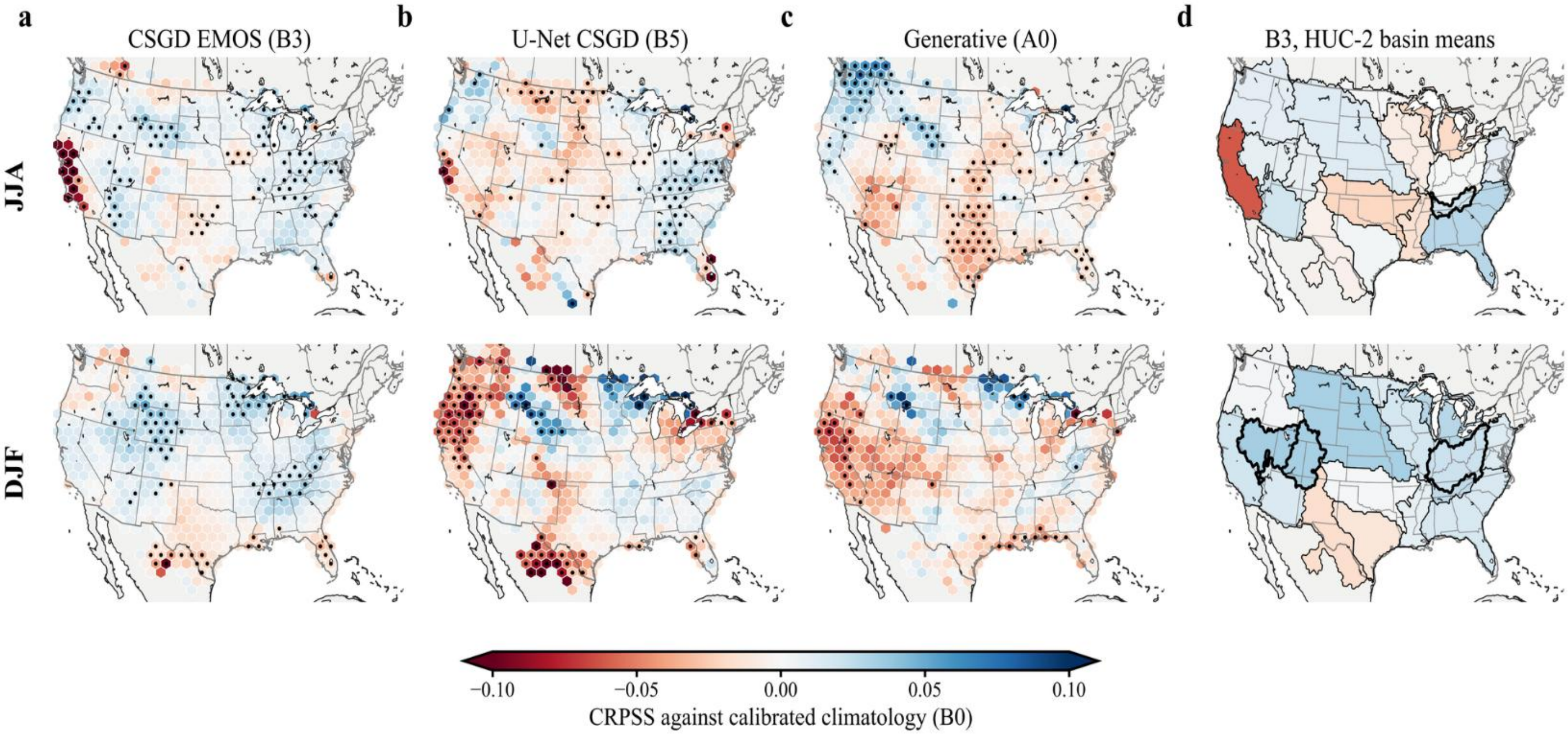

**Fig. 4.** CRPS skill against B0 of (a) B3, (b) B5 and (c) A0, pooled within hexagons, in JJA (top row) and DJF (bottom row). Dots mark hexagons whose 95 % block bootstrap interval excludes zero. (d) CRPS skill of B3 with ECC for weekly totals averaged over each HUC-2 basin. Thick outlines mark basins whose interval excludes zero.

Aggregating to river basins changes the result for B3. When the weekly totals are averaged over each HUC-2 basin before scoring, B3 with ECC has a basin CRPS skill of +0.006 [−0.002, 0.016] in summer and +0.014 [−0.003, 0.028] in winter (Fig. 4d, Table S2). Both values are larger than at the cell scale, and B3 is positive in 11 of the 17 basins in summer and in 13 in winter, although neither pooled interval excludes zero. The largest summer gains are in the Lower Colorado, Tennessee and South Atlantic Gulf basins, and the clearest loss is in California, where summer is nearly dry. In winter the largest gains are in the Missouri, Great Basin, Upper Colorado and Tennessee basins. A0, in contrast, is below B0 for basin totals in both seasons (−0.028 [−0.052, −0.007] in summer and −0.039 [−0.080, 0.001] in winter), and B5 is slightly below B0. Fitting the same EMOS directly to the basin means of the raw ensemble and the observations works at least as well. The direct basin EMOS reached +0.018 [0.004, 0.031] in summer and +0.018 [−0.004, 0.036] in winter, and it was better than B3 with ECC by 0.012 [0.004, 0.018] in summer and 0.003 [−0.002, 0.008] in winter.

## 4.4. Heavy weeks and reliability

On the threshold weighted CRPS above the climatological 0.90 quantile, A0 beats quantile mapping in summer by +0.011 [0.004, 0.016]. It is, however, below both B0 (−0.007 [−0.012, −0.002]) and B3 (−0.007 [−0.015, 0.001]). In winter only the contrast with B3 is clear of zero, and it favours B3 (−0.011 [−0.020, −0.003]). Since H2 required A0 to beat all three references, it is not supported (Table 3). The maps in Fig. 5c and e show where the tail gains of A0 over B2 come from, and Fig. 5d and f show the same score for B3 against B0. In summer the gains are positive in every region and largest over the West Coast and the Great Plains. In winter they are patchy and mostly not significant, with positive values over the Great Plains and the Southeast and slightly negative values along the West Coast.

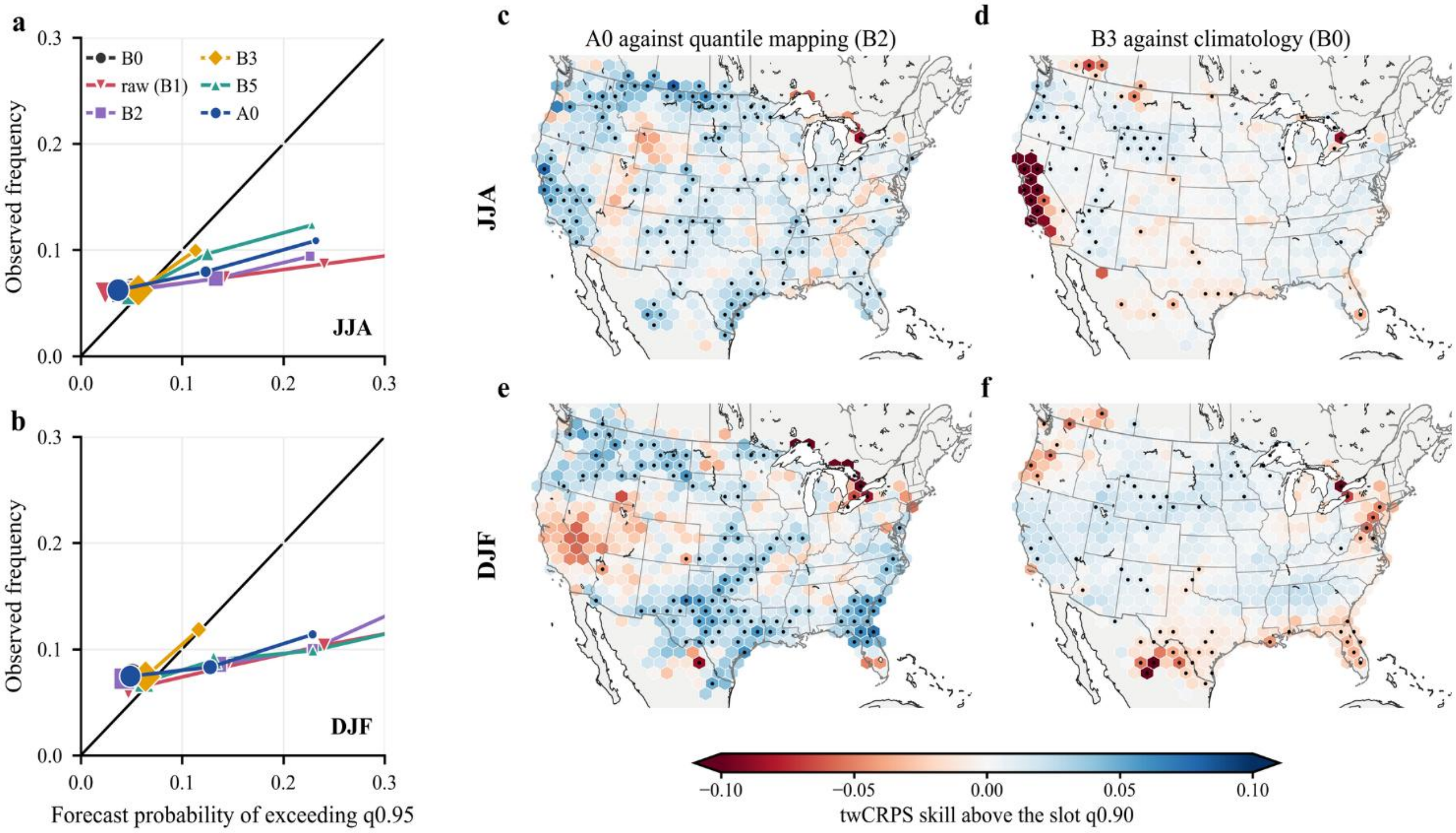

**Fig. 5.** (a, b) Reliability diagrams in JJA and DJF for the event that the weekly total exceeds the 0.95 quantile of the climatological sample. Symbol area is proportional to the square root of the fraction of forecasts in each probability bin. (c to f) Threshold weighted CRPS skill above the 0.90 quantile, for A0 against quantile mapping (B2) and for B3 against B0, pooled within hexagons. Dots mark hexagons whose 95 % interval excludes zero.

For the 0.95 exceedance event, the reliability diagrams (Fig. 5a, b) separate the methods more clearly than the scores do. The raw ensemble is overconfident in both seasons. It issues high probabilities too often, and the observed frequency in those bins is far lower. B0 is reliable by construction, but it almost never departs from the base rate of 5 %. B3 is the most reliable method, with a reliability term four to ten times smaller than that of A0, but its forecasts also stay close to the base rate. A0 and B2 issue a wider range of probabilities and are less reliable. The calibrators that are reliable stay close to climatology, and those that depart from climatology lose reliability.

## 4.5. Spatial structure

The tiling passed the seam test. With an identity map, the semivariogram of pairs centred on a patch edge differed from that of interior pairs by at most 1.5 % up to 500 km, against a tolerance of 5 %. The output also reproduced the input to within $10^{-6}$ (Fig. 6d). The negative control, which blends an independent field into each patch, differed by up to 30 %, which shows that the test can detect seams. For the A0 forecasts themselves, the same ratio relative to that of the observations ranged from 0.96 to 1.12, with a median of 1.03. This suggests a weak texture at some east to west lags. We report it, but we did not quantify its effect on the scores.

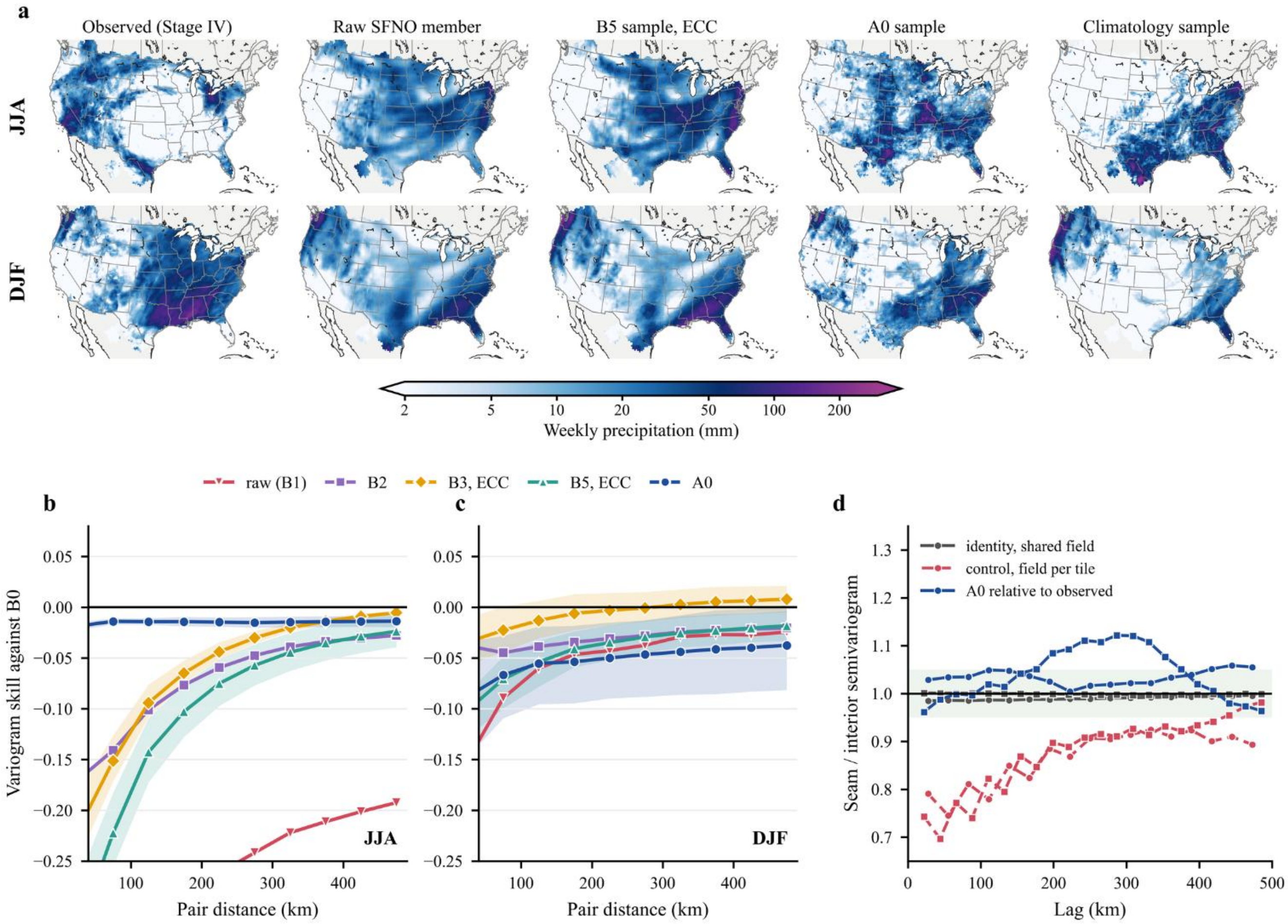

**Fig. 6.** Spatial structure. (a) One week per season as drawn by each method, for the week starting 19 August 2023 at lead week 6 (top) and the week starting 27 December 2018 at lead week 4 (bottom). The panels show the Stage IV total, the first raw member, the first B5 member after ECC, the first A0 sample and one climatological field. (b, c) Variogram skill against B0 by pair distance in JJA and DJF, with 95 %

intervals, for B3, B5 and A0. B3 and B5 obtain their spatial structure from ECC. (d) Seam test, showing the ratio of the semivariogram of cell pairs centred on a tile edge to that of interior pairs. It is shown for synthetic fields passed through the inference tiling (grey), for the negative control with an independent field in each tile (red, dashed) and for A0 samples relative to the observations (blue). Circles are north to south lags, squares are east to west lags, and the shaded band is the 5 % tolerance.

In summer, A0 has the most realistic spatial structure of all forecast methods, although B0 scores better (Fig. 6). Its variogram score is 1.4 % above that of B0, a skill of −0.014 [−0.019, −0.009]. This compares with −0.029 for B3 with ECC, −0.046 for B2 and −0.055 for B5 with ECC. The difference between A0 and B5 is +0.041 [0.018, 0.060], so H4 is supported in summer. The gap is largest for nearby cells. For pairs closer than 50 km, the variogram skill is −0.32 for B5 with ECC and −0.22 for B3 with ECC, while A0 stays near −0.02 at all distances (Fig. 6b). Because ECC copies the rank pattern of the raw members, it also copies their summer convective noise, which is too strong at short distances. A0 learns the spatial structure from observed fields in normal score space and so does not inherit this noise. In winter the order changes (Fig. 6c). B3 with ECC matches B0 (+0.002 [−0.012, 0.017]), and A0 is at −0.044 [−0.083, −0.009]. The difference between A0 and B5 is −0.017 [−0.053, 0.018], so H4 is not supported in winter. Winter precipitation is organised by large storms that the raw members already place well, which gives ECC a good template to copy.

The example weeks in Fig. 6a show the same contrast. In the week of Tropical Storm Hilary in August 2023, Stage IV recorded 174 mm at the marked cell in southern California. Every method gave less than 1 mm there, as expected for a storm at lead week 6. The methods differ in the texture of their fields rather than in where they place the rain. The B5 sample with ECC keeps the noisy pattern of the raw member, whereas the A0 sample varies more smoothly between neighbouring cells, as the observed field does. The Gulf Coast week of late December 2018 shows the same difference in winter.

## 4.6. Holdout and IMERG replicate

The holdout and the IMERG replicate test whether these results hold outside the development years and with a second truth product (Fig. 7, Table 3). In the holdout, the summer CRPS skill of B3 fell from +0.0045 to −0.0016, outside its cross validation interval, so the only positive summer CRPS result did not hold. The summer CRPS skill of A0 and B5 against B0 stayed inside their intervals, below or near zero. The tail skill of A0 against B2 held in both seasons (+0.013 in summer and +0.011 in winter). The summer variogram advantage of A0 over B5 kept its sign but fell to +0.004, well below its cross validation interval. In winter, A0 and B5 both scored above B0 on the holdout (+0.007 and +0.008), which is the opposite sign to cross validation. With only two winters, one of them during a strong El Niño, we treat this as variation between years rather than as evidence of skill. The basin scale skill of B3 with ECC held in the holdout winters (Table S3). In winter it was +0.020 [0.003, 0.036], inside its cross validation interval and positive in 15 of the 17 basins. It was positive in both winters, +0.031 in 2023/24 and +0.005 in 2024/25, and at every lead week from 3 to 6. Its interval stayed clear of zero (0.003 to 0.040) when runs of four consecutive initialisations were resampled together. The direct basin EMOS gave +0.023 [0.004, 0.046] in the same winters. In summer B3 with ECC was −0.011 [−0.026, 0.003], and it was positive in 6 of the 17 basins. A0 kept its loss on basin totals in summer (−0.030) and was close to B0 in winter (−0.001).

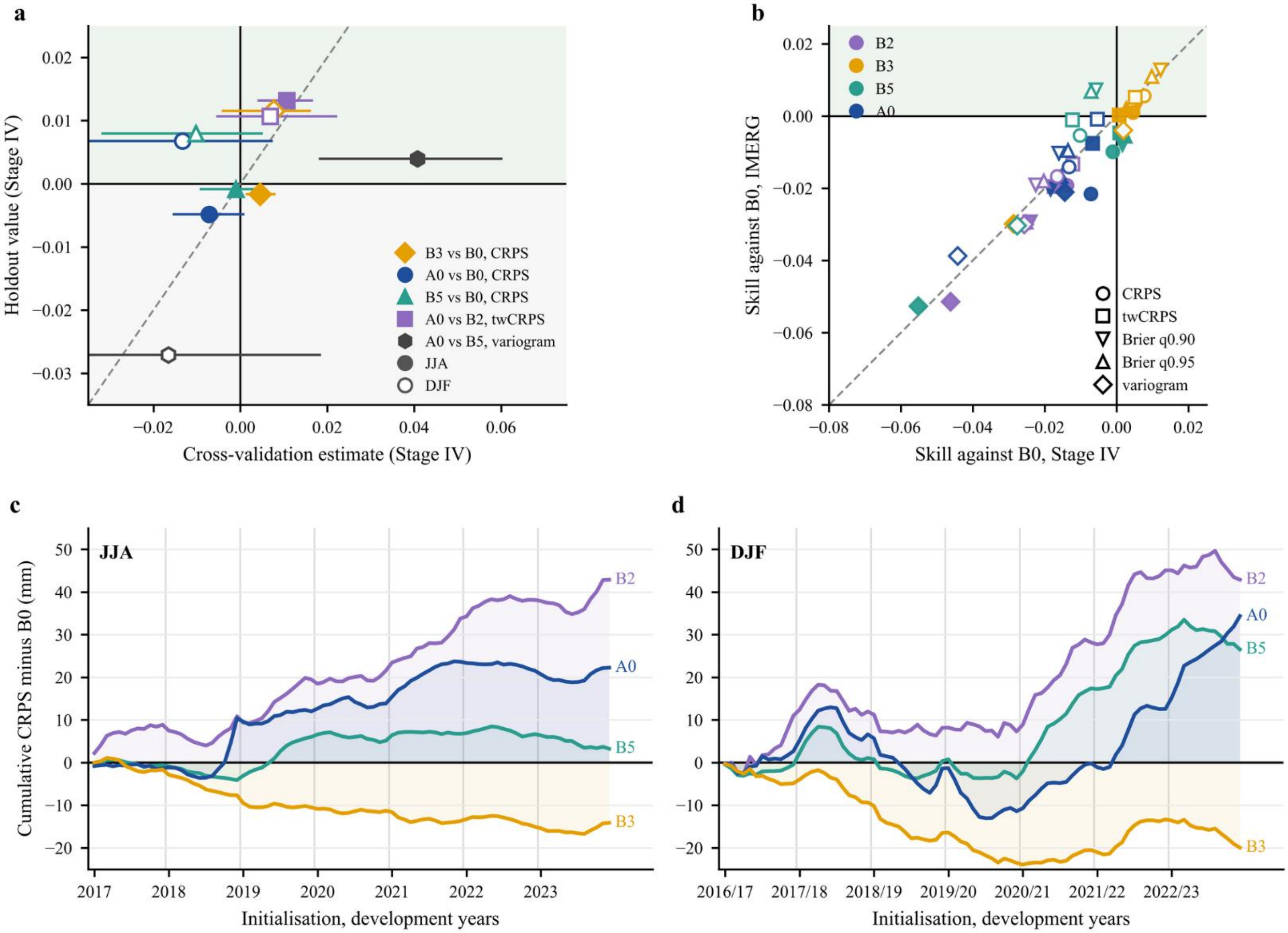

**Fig. 7.** Robustness of the results. (a) Holdout values against cross validation estimates on Stage IV for the five main contrasts, with horizontal lines for the cross validation intervals. Contrasts between two methods are differences of their skills against B0. Filled symbols are JJA and open symbols are DJF. (b) Skill against B0 with IMERG as the truth, plotted against the same skill with Stage IV, for four methods and five scores. (c, d) Cumulative difference between the CRPS of each method and that of B0 over the development initialisations in time order, for JJA and DJF. Positive values mean a loss against climatology. The raw ensemble lies far above the axis range and is not shown.

The IMERG replicate agrees with Stage IV on almost every contrast (Fig. 7b). The two products agree closely on weekly totals, with a correlation of the domain mean of 0.91 to 0.97 and a median cell correlation of 0.82 to 0.86 in every year. IMERG is, however, 4 % to 16 % wetter than Stage IV before 2010 and 2 % to 6 % drier after 2016, a change that coincides with the move from TRMM to GPM inputs. Against IMERG, no method beats B0 on the CRPS. The summer EMOS skill falls to +0.0010 [−0.0002, 0.0023] and is no longer significant. A0 is below B0 in both seasons (−0.022 [−0.038, −0.007] in summer and −0.014 [−0.033, 0.002] in winter). On the threshold weighted CRPS, A0 beats B2 in both seasons, by +0.012 [0.007, 0.019] in summer and +0.012 [0.001, 0.024] in winter. Its summer variogram advantage over B5 is +0.032 [0.014, 0.044]. On basin totals, B3 with ECC is close to B0 against IMERG (−0.005 [−0.012, 0.000] in summer and +0.009 [−0.003, 0.019] in winter).

The cumulative CRPS differences in Fig. 7c and d show how these totals build up over the development years. In summer, B2 and A0 lose to climatology on 65 % and 62 % of the initialisations, and their curves rise steadily. Their losses are therefore spread over many forecasts rather than caused by a few bad ones. B3 is better than climatology on 63 % of the summer initialisations, and its curve drifts slowly downward in both seasons. In winter about half of each total comes from five initialisations, which explains why the winter intervals are wide.

Taken together, two results hold on both truth products and in the holdout. No method reliably beats calibrated climatology on the CRPS at weeks 3 to 6. The generative calibrator beats quantile mapping on the threshold weighted CRPS. A third result, the more realistic summer spatial structure of the generative calibrator compared with a per cell model with ECC, holds on both truth products and keeps its sign in the holdout, where it is smaller. A fourth result, the basin scale skill of EMOS, is significant in the held out winters.

# 5. Discussion

## 5.1. What calibration does for an AI ensemble at weeks 3 to 6

The raw HENS-SFNO ensemble cannot be used directly for weekly precipitation at weeks 3 to 6. In summer it is too dry over most of the domain, its spread is well below its error, and its heavy weeks are about one third too light. As a result, its summer CRPS is 12 % worse than that of climatology. Calibration removes almost all of these errors. B3 raises the summer spread ratio from 0.58 to 0.94 and the 0.99 quantile ratio from 0.68 to 1.03. It also turns a loss of 12 % into skill that is equal to or slightly above that of climatology at the cell scale. A0 also removes most of the loss, and in addition it produces realistic precipitation fields. This is the first practical message of the study for anyone who wants to use an AI ensemble in subseasonal water applications. The raw model output must be calibrated, and even a simple method with six coefficients is enough to make it reliable.

The benchmark we used is strict on purpose. B0 is built from all observed weeks from 2002 to October 2023 that lie within 15 days of the target date. It leaves out the test season year and keeps whole observed fields as members. It is therefore reliable by construction, as sharp as the local climate allows, and realistic in its spatial structure. Physics based systems also have low precipitation skill over the United States at these leads (Vitart et al., 2017; Pegion et al., 2019; de Andrade et al., 2019), and earlier calibration studies over North America reported modest gains at weeks 3 and 4 (Vigaud et al., 2017; Scheuerer et al., 2020). Skill measured against a reference that does not follow the local seasonal cycle can appear much larger than it is (Hamill and Juras, 2006). Our results show where an AI ensemble stands against a reference of this strength, and the gains discussed below are those that remain after this test.

## 5.2. The generative calibrator improves the tail and the spatial structure

The generative calibrator gave two improvements that held on both truth products. The first is in the upper tail. On the threshold weighted CRPS above the climatological 0.90 quantile, A0 beat quantile mapping in summer on both truth products (+0.011 and +0.012), in winter against IMERG (+0.012) and in both holdout seasons (+0.013 and +0.011). In the one remaining test, winter against Stage IV, the gain had the same sign (+0.007). Quantile mapping is the most common correction for model precipitation and is widely applied before hydrologic modelling. It corrects the distribution of each member, and its pooled spread is close to correct, with a summer spread ratio of 0.95 against 0.85 for A0. The tail gain of A0 therefore does not come from a wider spread. A0 instead learns the conditional distribution of the observed week directly. In summer the gain was positive in every region and largest over the West Coast and the Great Plains.

The second improvement is the summer spatial structure. In JJA, A0 had the best variogram score of all forecast methods, although climatology scored better. Its advantage over the U-Net with ECC was +0.041 on Stage IV and +0.032 on IMERG, and it kept the same sign in the holdout, although it was much smaller there (+0.004). The gap is largest for nearby cells, where B5 and B3 with ECC lose 22 % to 32 % against climatology while A0 stays within 2 %. The reason lies in how ECC works. ECC reorders the calibrated samples to follow the rank pattern of the raw members (Schefzik et al., 2013), so it also copies their texture, and in summer this texture is dominated by convective noise at short distances. A0 learns its spatial structure from observed fields and does not inherit this noise. In winter the raw members already place large storms realistically, so ECC has a good template to copy, and B3 with ECC has the best variogram score. The choice between ECC and a generative calibrator should therefore depend on how realistic the dependence structure of the raw ensemble is. This question has received less attention than the correction of marginal errors (Wilks, 2015). For applications that use whole fields as input, such as distributed hydrologic models or flood screening, realistic summer fields matter more than a small change in the CRPS at single cells.

At single cells, A0 did not improve the CRPS over B0 or B3. Given the size of the training set, this is not surprising. Each season has only 84 initialisations, whereas generative weather models such as GenCast (Price et al., 2025) and CorrDiff (Mardani et al., 2025) learn from decades of daily fields. A0 still gave better tails than quantile mapping and better summer fields than ECC from such a small sample, which suggests that the approach would benefit from longer hindcasts.

### 5.3. Basin scale skill

When weekly totals were averaged over HUC-2 basins, the skill of EMOS grew. Against Stage IV the basin CRPS skill of B3 with ECC was +0.006 in summer and +0.014 in winter, larger than at the cell scale, and EMOS fitted directly to the basin means reached +0.018 in both seasons, which was significant in summer. Averaging over a basin removes the small scale part of the weekly total, which cannot be predicted three to six weeks ahead. It keeps the part that is tied to the large scale flow, which the AI ensemble does capture. The gain also held outside the development years. In the holdout winters, the basin skill was +0.020 [0.003, 0.036] for B3 with ECC, positive in 15 of the 17 basins, in each of the two winters and at every lead week, and +0.023 [0.004, 0.046] for the direct basin EMOS. In the holdout summers neither version beat climatology. Calibrating the basin totals directly was as good as or better than calibrating each cell and combining the cells with ECC, and it was significantly better in summer cross validation. For basin totals the simpler route is therefore enough, and per cell calibration with ECC is needed only when whole fields are required. Many subseasonal decisions, such as reservoir operations, drought outlooks and water allocation, are made at this scale. The result shows that a calibrated AI ensemble already carries useful information for basin planning at weeks 3 to 6, at least in winter. It also shows that this information can be extracted with a method that is cheap, transparent and easy to run operationally.

## 5.4. Circulation predictors

Adding the DLESyM z500 components and the MJO and ENSO indices did not improve A0. These are the main sources of subseasonal predictability over North America (Mariotti et al., 2020), which suggests that the precipitation fields of the SFNO ensemble already carry most of the information that the circulation provides at these leads. In practice, this means that the calibrator needs only the output of the AI ensemble itself and no second model.

## 5.5. A robust evaluation framework

Each conclusion in this paper was tested in three ways. The main contrasts were scored against two truth products, and the final models were scored once on four held out seasons. The tiling of the generative model was also checked with a seam test that included a negative control. These checks changed the conclusions. The small summer CRPS gain of B3 at single cells did not hold in the holdout. The IMERG replicate also showed that the bias between IMERG and Stage IV changed with the switch from TRMM to GPM inputs, which matters for any study that trains on one period and tests on another. The tail gain of A0 over quantile mapping passed all of these checks, and the summer spatial advantage of A0 held on both truth products and kept its sign in the holdout. The basin skill of EMOS was significant in the held out winters. These are therefore the most robust results of the study. The framework itself, with the calibrated climatology, the fair and weighted scores, the year block bootstrap and the seam test, is general and can be applied to any AI ensemble and any variable. Part of what makes the comparison fair is that the tails are scored with proper weighted scores rather than with a few extreme cases chosen after the fact (Lerch et al., 2017).

## 5.6. Limitations and next steps

This study used one AI ensemble with 64 members over the contiguous United States, and applying the same framework to other AI ensembles, such as those built on GenCast or AIFS, is a natural next step. The fair scores used here limit the effect of ensemble size on the comparison (Ferro, 2014; Leutbecher, 2019). Extending the basin scores to smaller basins and coupling the calibrated fields to a hydrologic model would show the value of the basin skill for streamflow and reservoir inflow. A longer hindcast period would allow the generative calibrator to learn more of the conditional signal. It would also give the winter analysis, which we report descriptively, enough years for a formal test.

## 6. Conclusions

AI weather models make large subseasonal ensembles cheap, and this study shows how these ensembles can be turned into useful precipitation forecasts at weeks 3 to 6. The raw HENS-SFNO ensemble places the rain in the right regions. In summer, however, it is too dry, has too little spread and too few heavy weeks, and its CRPS is 12 % worse than that of climatology. Calibration corrects these errors. Even a six parameter EMOS brings the spread, the heavy weeks and the reliability of the forecasts close to those of the observations.

The best method depends on the application. For river basin totals, EMOS beats a strict calibrated climatology in the held out winters, and fitting it directly to the basin totals works at least as well as calibrating each cell. Many subseasonal water decisions are made at this scale, and the method is cheap, transparent and easy to run operationally. For whole precipitation fields, the flow matching calibrator is a better choice than per cell calibration with ensemble copula coupling. It also forecasts heavy weeks better than quantile mapping, which is the correction most often applied before hydrologic modelling. In summer it also produces fields whose spatial structure is much closer to the observed one than that of per cell calibration with ensemble copula coupling. At single grid cells no method beats calibrated climatology by a clear margin. This most likely reflects the limits of predictability at these leads rather than a weakness of any one calibrator. Circulation predictors from a second AI model did not add skill, so the calibrators need only the output of the ensemble itself.

The evaluation framework is a contribution in its own right. It combines a calibrated climatology as the reference, fair and weighted scores, two truth products, a held out test and a seam test for tiled generative models. Together these elements separate real gains from gains that depend on a single choice made by the analyst. We recommend this framework for any study that calibrates or compares AI ensembles at subseasonal leads.

Three steps would build on these results. Longer hindcasts would give the generative calibrator more data from which to learn the conditional signal. Applying the framework to other AI ensembles would show how general the findings are. Finally, coupling the calibrated fields to a hydrologic model would turn the basin skill shown here into forecasts of streamflow and reservoir inflow.

## Software and data availability

The code used in this study is archived at Zenodo (https://doi.org/10.5281/zenodo.24797145).

All data used are publicly available. Stage IV precipitation analyses were obtained from the NSF NCAR Geoscience Data Exchange (https://doi.org/10.5065/D6PG1QDD). GPM IMERG V07 Final daily precipitation was obtained from the NASA GES DISC (https://doi.org/10.5067/GPM/IMERGDF/DAY/07). ERA5 data, used for the forecast initial conditions and the verification mask, were obtained from the Copernicus Climate Data Store (https://doi.org/10.24381/cds.adbb2d47). HUC-2 boundaries come from the Watershed Boundary Dataset of the U.S. Geological Survey (https://www.usgs.gov/national-hydrography/watershed-boundary-dataset).

## CRediT authorship contribution statement

Mohammad G. Torghabeh: Conceptualization, Methodology, Software, Formal analysis, Investigation, Data curation, Visualization, Writing (original draft). Mohammad Khanjani: Validation, Writing (review and editing).

## Declaration of competing interest

The authors declare that they have no known competing financial interests or personal relationships that could have appeared to influence the work reported in this paper.

## Funding

This research did not receive any funding.

# Supplementary file

## Contents

**Table S1.** Skill against calibrated climatology (B0) for every method, score and season on Stage IV, and for B1, B2, B3, B5 and A0 on IMERG, with 95 % year block bootstrap intervals.

| Truth | Season | Method | CRPSS | twCRPSS | BSS q0.90 | BSS q0.95 | Variogram skill |
|---|---|---|---|---|---|---|---|
| Stage IV | JJA | B1 | −0.116 [−0.130, −0.100] | −0.039 [−0.047, −0.029] | −0.155 [−0.192, −0.117] | −0.107 [−0.138, −0.073] | −0.235 [−0.272, −0.186] |
| Stage IV | JJA | B2 | −0.014 [−0.019, −0.008] | −0.017 [−0.020, −0.014] | −0.024 [−0.032, −0.015] | −0.025 [−0.033, −0.017] | −0.046 [−0.058, −0.031] |
| Stage IV | JJA | B3 | +0.005 [0.002, 0.008] | +0.001 [−0.003, 0.004] | +0.006 [0.003, 0.010] | +0.003 [0.000, 0.006] | −0.029 [−0.034, −0.023] |
| Stage IV | JJA | B5 | −0.001 [−0.009, 0.005] | +0.001 [−0.003, 0.006] | +0.002 [−0.008, 0.014] | +0.002 [−0.007, 0.016] | −0.055 [−0.074, −0.034] |
| Stage IV | JJA | B6 | −0.372 [−0.380, −0.363] | −0.054 [−0.059, −0.049] | −0.216 [−0.222, −0.208] | −0.124 [−0.134, −0.116] | −0.762 [−0.817, −0.691] |
| Stage IV | JJA | A0 | −0.007 [−0.015, 0.001] | −0.007 [−0.012, −0.002] | −0.018 [−0.026, −0.011] | −0.015 [−0.020, −0.011] | −0.014 [−0.019, −0.009] |
| Stage IV | JJA | A1 | −0.012 [−0.021, −0.004] | −0.010 [−0.014, −0.005] | −0.027 [−0.038, −0.017] | −0.022 [−0.028, −0.016] | −0.021 [−0.033, −0.010] |
| Stage IV | JJA | A2 | −0.011 [−0.016, −0.006] | −0.009 [−0.013, −0.006] | −0.027 [−0.033, −0.021] | −0.022 [−0.025, −0.018] | −0.022 [−0.030, −0.013] |
| Stage IV | JJA | A3 | −0.013 [−0.022, −0.005] | −0.008 [−0.013, −0.004] | −0.022 [−0.028, −0.016] | −0.019 [−0.024, −0.014] | −0.022 [−0.030, −0.013] |
| Stage IV | DJF | B1 | −0.031 [−0.079, 0.006] | −0.046 [−0.091, −0.018] | −0.098 [−0.204, −0.027] | −0.107 [−0.213, −0.040] | −0.034 [−0.075, 0.006] |
| Stage IV | DJF | B2 | −0.017 [−0.039, 0.001] | −0.012 [−0.027, −0.003] | −0.022 [−0.055, −0.002] | −0.020 [−0.045, −0.006] | −0.026 [−0.055, −0.003] |
| Stage IV | DJF | B3 | +0.008 [−0.004, 0.016] | +0.005 [−0.001, 0.009] | +0.012 [0.002, 0.019] | +0.010 [0.000, 0.015] | +0.002 [−0.012, 0.017] |
| Stage IV | DJF | B5 | −0.010 [−0.032, 0.005] | −0.012 [−0.028, −0.002] | −0.006 [−0.044, 0.018] | −0.007 [−0.042, 0.014] | −0.028 [−0.042, −0.013] |
| Stage IV | DJF | B6 | −0.388 [−0.417, −0.365] | −0.065 [−0.072, −0.054] | −0.151 [−0.167, −0.126] | −0.073 [−0.081, −0.061] | −0.366 [−0.431, −0.301] |
| Stage IV | DJF | A0 | −0.013 [−0.037, 0.007] | −0.005 [−0.016, 0.002] | −0.016 [−0.046, 0.007] | −0.013 [−0.032, 0.000] | −0.044 [−0.083, −0.009] |

| Truth | Season | Method | CRPSS | twCRPSS | BSS q0.90 | BSS q0.95 | Variogram skill |
|---|---|---|---|---|---|---|---|
| Stage IV | DJF | A1 | −0.017 [−0.036, −0.001] | −0.013 [−0.024, −0.004] | −0.022 [−0.048, 0.006] | −0.023 [−0.042, −0.006] | −0.066 [−0.107, −0.033] |
| Stage IV | DJF | A2 | −0.026 [−0.056, 0.002] | −0.013 [−0.028, −0.002] | −0.025 [−0.062, 0.003] | −0.019 [−0.044, −0.001] | −0.080 [−0.145, −0.025] |
| Stage IV | DJF | A3 | −0.017 [−0.041, 0.006] | −0.006 [−0.017, 0.005] | −0.009 [−0.040, 0.021] | −0.010 [−0.030, 0.009] | −0.067 [−0.118, −0.021] |
| IMERG | JJA | B1 | −0.120 [−0.137, −0.100] | −0.052 [−0.059, −0.044] | −0.116 [−0.143, −0.089] | −0.104 [−0.127, −0.082] | −0.240 [−0.273, −0.198] |
| IMERG | JJA | B2 | −0.019 [−0.026, −0.012] | −0.019 [−0.025, −0.015] | −0.029 [−0.035, −0.024] | −0.029 [−0.035, −0.025] | −0.051 [−0.065, −0.036] |
| IMERG | JJA | B3 | +0.001 [0.000, 0.002] | 0.000 [−0.002, 0.002] | +0.003 [0.001, 0.006] | +0.002 [−0.001, 0.005] | −0.030 [−0.037, −0.021] |
| IMERG | JJA | B5 | −0.010 [−0.015, −0.005] | −0.005 [−0.009, −0.001] | −0.008 [−0.013, −0.002] | −0.006 [−0.010, −0.001] | −0.053 [−0.066, −0.037] |
| IMERG | JJA | A0 | −0.022 [−0.038, −0.007] | −0.008 [−0.011, −0.004] | −0.020 [−0.026, −0.014] | −0.017 [−0.020, −0.013] | −0.021 [−0.027, −0.015] |
| IMERG | DJF | B1 | −0.069 [−0.114, −0.031] | −0.097 [−0.164, −0.051] | −0.194 [−0.323, −0.099] | −0.208 [−0.360, −0.106] | −0.093 [−0.139, −0.047] |
| IMERG | DJF | B2 | −0.017 [−0.032, −0.003] | −0.013 [−0.027, −0.004] | −0.019 [−0.044, −0.002] | −0.018 [−0.043, −0.002] | −0.030 [−0.042, −0.019] |
| IMERG | DJF | B3 | +0.006 [−0.002, 0.011] | +0.005 [−0.001, 0.009] | +0.013 [−0.002, 0.022] | +0.011 [0.000, 0.018] | −0.004 [−0.009, 0.002] |
| IMERG | DJF | B5 | −0.005 [−0.020, 0.006] | −0.001 [−0.012, 0.007] | +0.007 [−0.019, 0.026] | +0.007 [−0.016, 0.023] | −0.030 [−0.039, −0.023] |
| IMERG | DJF | A0 | −0.014 [−0.033, 0.002] | −0.001 [−0.009, 0.006] | −0.010 [−0.035, 0.011] | −0.010 [−0.029, 0.006] | −0.039 [−0.082, −0.008] |

**Table S2.** Secondary metrics. The table gives the spread ratio, the q0.99 ratio of forecast to observed values (pooled), the reliability term ($\times 10^3$) for exceeding the slot quantiles q0.90 and q0.95, the CRPSS of HUC-2 basin means against B0 (for B3 and B5 scored with the standard CRPS of their ECC members), and the Diebold–Mariano statistic against B0 with its p value. A negative statistic favours the method.

| Truth | Season | Method | Spread-skill | q0.99 ratio | Rel. q0.90 | Rel. q0.95 | Basin CRPSS | Diebold-Mariano |
| --- | --- | --- | --- | --- | --- | --- | --- | --- |
| Stage IV | JJA | B0 | 0.93 | 0.97 | 0.31 | 0.16 | – | – |
| Stage IV | JJA | B1 | 0.58 | 0.68 | 16.06 | 6.19 | −0.183 [−0.220, −0.144] | +12.25 (<0.001) |
| Stage IV | JJA | B2 | 0.95 | 0.99 | 2.65 | 1.15 | −0.001 [−0.012, 0.009] | +3.23 (0.001) |
| Stage IV | JJA | B3 | 0.94 | 1.03 | 0.20 | 0.18 | +0.006 [−0.002, 0.016] | −2.43 (0.015) |
| Stage IV | JJA | B5 | 0.85 | 0.95 | 0.50 | 0.23 | −0.009 [−0.020, 0.001] | +0.39 (0.693) |
| Stage IV | JJA | A0 | 0.85 | 0.91 | 2.00 | 0.71 | −0.028 [−0.051, −0.007] | +1.64 (0.102) |
| Stage IV | JJA | A1 | 0.86 | 0.93 | 2.72 | 0.96 | −0.020 [−0.039, −0.002] | +2.68 (0.007) |
| Stage IV | JJA | A2 | 0.87 | 0.93 | 2.62 | 0.87 | −0.031 [−0.046, −0.018] | +3.25 (0.001) |
| Stage IV | JJA | A3 | 0.91 | 0.97 | 2.14 | 0.73 | −0.027 [−0.048, −0.009] | +3.17 (0.002) |
| Stage IV | DJF | B0 | 0.92 | 0.92 | 1.58 | 0.68 | – | – |
| Stage IV | DJF | B1 | 0.91 | 0.93 | 13.84 | 8.21 | −0.002 [−0.063, 0.049] | +2.03 (0.042) |
| Stage IV | DJF | B2 | 0.93 | 0.99 | 4.14 | 1.71 | −0.002 [−0.036, 0.025] | +1.88 (0.060) |
| Stage IV | DJF | B3 | 0.99 | 1.02 | 0.34 | 0.13 | +0.014 [−0.003, 0.028] | −1.53 (0.127) |
| Stage IV | DJF | B5 | 0.97 | 1.02 | 1.98 | 1.01 | −0.009 [−0.042, 0.014] | +1.31 (0.189) |
| Stage IV | DJF | A0 | 0.90 | 0.96 | 2.91 | 1.02 | −0.039 [−0.080, 0.001] | +1.41 (0.159) |

| Truth | Season | Method | Spread-skill | q0.99 ratio | Rel. q0.90 | Rel. q0.95 | Basin CRPSS | Diebold-Mariano |
|---|---|---|---|---|---|---|---|---|
| Stage IV | DJF | A1 | 0.89 | 0.96 | 3.74 | 1.66 | −0.046 [−0.079, −0.024] | +2.01 (0.045) |
| Stage IV | DJF | A2 | 0.91 | 0.98 | 4.00 | 1.43 | −0.056 [−0.110, −0.006] | +2.11 (0.035) |
| Stage IV | DJF | A3 | 0.92 | 1.00 | 2.50 | 1.05 | −0.039 [−0.085, 0.008] | +1.48 (0.140) |
| IMERG | JJA | B0 | 0.97 | 1.00 | 0.00 | 0.01 | – | – |
| IMERG | JJA | B1 | 0.64 | 0.73 | 10.02 | 4.74 | −0.181 [−0.214, −0.143] | +11.12 (<0.001) |
| IMERG | JJA | B2 | 0.95 | 0.99 | 2.30 | 0.88 | −0.011 [−0.026, 0.003] | +3.93 (<0.001) |
| IMERG | JJA | B3 | 0.98 | 1.06 | 0.07 | 0.06 | −0.005 [−0.012, 0.000] | −0.75 (0.453) |
| IMERG | JJA | B5 | 0.92 | 1.01 | 0.70 | 0.22 | −0.026 [−0.038, −0.016] | +3.17 (0.002) |
| IMERG | JJA | A0 | 0.85 | 0.90 | 1.58 | 0.49 | −0.051 [−0.086, −0.021] | +3.34 (0.001) |
| IMERG | DJF | B0 | 0.93 | 0.93 | 0.93 | 0.47 | – | – |
| IMERG | DJF | B1 | 0.90 | 0.94 | 23.12 | 14.33 | −0.040 [−0.095, 0.006] | +5.04 (<0.001) |
| IMERG | DJF | B2 | 0.94 | 0.98 | 3.13 | 1.34 | −0.003 [−0.028, 0.018] | +2.39 (0.017) |
| IMERG | DJF | B3 | 1.04 | 1.07 | 0.05 | 0.03 | +0.009 [−0.003, 0.019] | −1.60 (0.109) |
| IMERG | DJF | B5 | 0.99 | 1.03 | 0.72 | 0.36 | −0.005 [−0.028, 0.012] | +1.02 (0.310) |
| IMERG | DJF | A0 | 0.93 | 0.95 | 1.83 | 0.74 | −0.029 [−0.059, −0.007] | +1.87 (0.062) |

**Table S3.** CRPS skill of HUC-2 basin mean weekly totals against B0 in the holdout seasons (Stage IV), compared with cross validation. Holdout intervals come from 10,000 bootstrap samples of the 24 holdout initialisations in each season, and cross validation intervals come from the year block bootstrap. The CSGD methods (B3, B5) obtain their spatial structure from ECC.

| Season | Method | Holdout CRPSS [95%] | Basins positive | Cross validation CRPSS [95%] | Holdout against cross validation |
| --- | --- | --- | --- | --- | --- |
| JJA | B1 | −0.145 [−0.212, −0.082] | 3/17 | −0.183 [−0.220, −0.144] | Inside interval |
| JJA | B2 | −0.019 [−0.047, 0.006] | 6/17 | −0.001 [−0.012, 0.009] | Same sign |
| JJA | B3 | −0.011 [−0.026, 0.003] | 6/17 | +0.006 [−0.002, 0.016] | Opposite sign |
| JJA | B5 | −0.018 [−0.036, 0.000] | 6/17 | −0.009 [−0.020, 0.001] | Inside interval |
| JJA | A0 | −0.030 [−0.060, −0.001] | 9/17 | −0.028 [−0.051, −0.007] | Inside interval |
| DJF | B1 | −0.006 [−0.044, 0.028] | 11/17 | −0.002 [−0.063, 0.049] | Inside interval |
| DJF | B2 | +0.016 [−0.006, 0.037] | 13/17 | −0.002 [−0.036, 0.025] | Opposite sign |
| DJF | B3 | +0.020 [0.003, 0.036] | 15/17 | +0.014 [−0.003, 0.028] | Inside interval |
| DJF | B5 | +0.012 [−0.010, 0.034] | 10/17 | −0.009 [−0.042, 0.014] | Opposite sign |
| DJF | A0 | −0.001 [−0.032, 0.028] | 8/17 | −0.038 [−0.080, 0.001] | Inside interval |